\documentclass[pdflatex,sn-nature]{sn-jnl}

\usepackage{graphicx}%
\usepackage{amsmath,amssymb,amsfonts}%
\usepackage{bm}%
\usepackage{xcolor}%
\usepackage{textcomp}%
\usepackage{booktabs}%
\usepackage{tabularx}%
\graphicspath{{figures_en/}}

\newcommand{\vect}[1]{\bm{#1}}

\newcommand{\degps}{$^\circ$\,s$^{-1}$}

\makeatletter\if@vrulerlinenumberon\unsetvruler\setvruler[12bp][1][1][3][1][26pt][26pt][-7pt][0.99\textheight]\fi\makeatother
\begin{document}

\title[Spiral drift of a self-unwinding deployer]{Unanticipated spiral drift of a self-unwinding deployer for deep-sea neutrino telescope arrays}

\author[1,3]{\fnm{Xu} \sur{Guo}}
\author[1,3]{\fnm{Yu} \sur{Chen}}
\author[1,3]{\fnm{Si} \sur{Zou}}
\author[1]{\fnm{Chang} \sur{Huang}}
\author[1,3]{\fnm{Xiaoxian} \sur{Guo}}
\author[3]{\fnm{Junchao} \sur{Ma}}
\author[2]{\fnm{Hualin} \sur{Mei}}
\author*[1,3]{\fnm{Xinliang} \sur{Tian}}\email{tianxinliang@sjtu.edu.cn}

\affil*[1]{\orgdiv{State Key Laboratory of Ocean Engineering}, \orgname{Shanghai Jiao Tong University}, \orgaddress{\city{Shanghai}, \postcode{200240}, \country{China}}}
\affil[2]{\orgdiv{Tsung-Dao Lee Institute \& School of Physics and Astronomy}, \orgname{Shanghai Jiao Tong University}, \orgaddress{\city{Shanghai}, \postcode{201210}, \country{China}}}
\affil[3]{\orgname{Shanghai Jiao Tong University Hainan Research Institute}, \orgaddress{\city{Sanya}, \postcode{572000}, \country{China}}}

\abstract{Neutrino telescopes observe the high-energy Universe with optical sensors that record rare neutrino interactions across a cubic kilometre or more of deep water or ice. In deep-sea telescopes these sensors hang on hundreds of strings, several hundred metres long and tens of metres apart, which must be installed without drifting into one another. Self-unwinding deployers, which install a string from a buoyant drum that rises and pays it out, were expected to rise almost vertically, drifting slightly with the current. Here we report that, in a sea trial at a water depth of about 1,900~m, such a deployer instead drifted against the estimated current, reversed its drift and yawed by more than half a revolution while paying out a 220~m string, a motion we call spiral drift. Its motion relative to the water rotated with the drum axis, consistent with a body-fixed, Magnus-type lateral force from the unwinding rotation. Cable tension at offset exit points can yaw the deployer and rotate this force with it. Still-water tests support the force, and a coupled yaw--translation model the yaw. Because the cable payout locks the spin ratio near one, the drum rotation is inherent to self-unwinding. In the model, a yaw number separates straight drift from curled, self-limiting paths; in a 650~m scenario, yaw reduced the maximum excursion to about a third of that with a fixed axis. A free heading, an offset cable exit and the initial azimuth are candidate passive measures for installing strings in dense arrays.}


\maketitle

\section{Introduction}\label{sec:intro}

Neutrinos pass through matter almost without interacting, so they reach the Earth from distant astrophysical sources undeflected and unabsorbed. Detecting their rare interactions, however, requires a cubic kilometre or more of a transparent medium instrumented with optical sensors that record the Cherenkov light of the charged particles produced~\cite{icecube}. The IceCube Neutrino Observatory, built in this way in the Antarctic ice, discovered high-energy neutrinos of astrophysical origin~\cite{icecube}, a result recognized by the 2026 Nobel Prize in Physics~\cite{nobel}. Deep-sea telescopes follow the same principle with seawater as the detection medium: they are built from hundreds of vertical detector strings, each up to several hundred metres long, anchored to the seabed at depths of a few kilometres~\cite{loi,trident}. The horizontal spacing between strings is about 90~m in the ARCA array and about 20~m in the ORCA array of KM3NeT~\cite{loi,margiotta}, and the TRopIcal DEep-sea Neutrino Telescope (TRIDENT) plans more than 1,200 strings at inter-string distances of 70 and 110~m~\cite{trident}. Each string must therefore be lowered through kilometres of water and installed beside strings that are already in place; a string installed off its planned position risks colliding or entangling with its neighbours.

\begin{figure}[!htb]
\centering
\includegraphics[width=\textwidth]{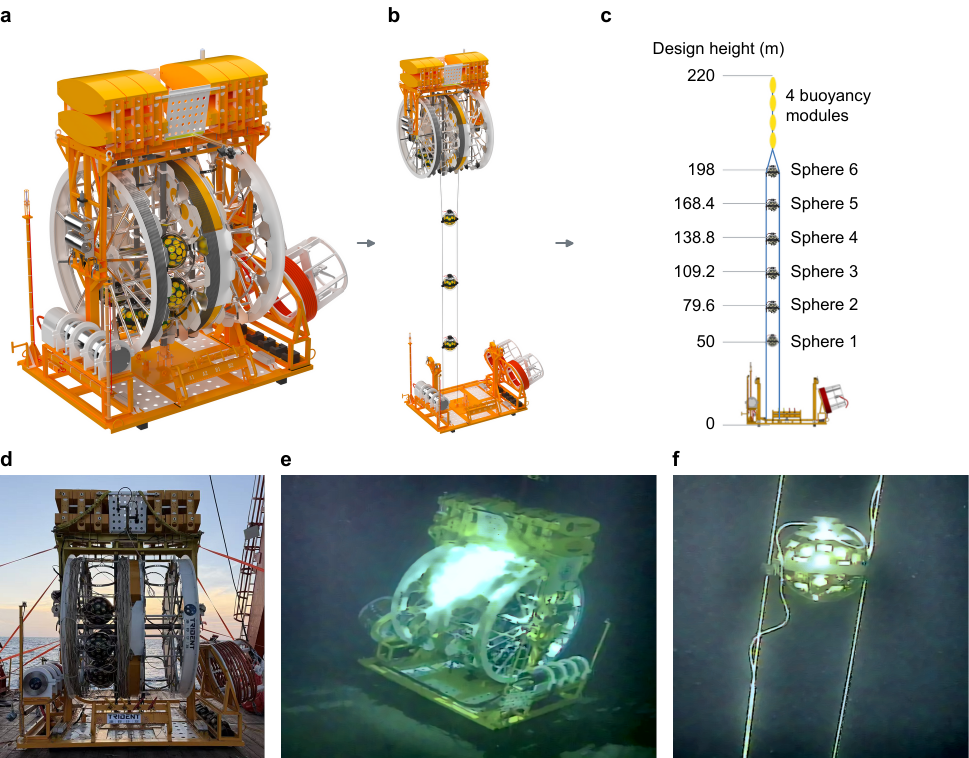}
\caption{\textbf{SPIDER deployment sequence, design layout of the trial string and photographs from the trial.} \textbf{a}, Configuration on the seabed. \textbf{b}, Drum unwinding, with the instrument spheres leaving the drum one after another. \textbf{c}, Front view of the deployed string with the design heights of its components; spheres are numbered 1--6 from bottom to top, and four buoyancy modules occupy the 198--220~m segment. \textbf{d}, The loaded deployer on the deck of the support vessel. \textbf{e}, The deployer on its base on the seabed before lift-off, recorded by the ROV. \textbf{f}, An instrument sphere of the deployed string between its two strength members, recorded by the ROV. Panels \textbf{a} and \textbf{b} are three-dimensional renderings and panel \textbf{c} is not to scale; the ROV frames are enhanced for display only (Methods). Supplementary Video~1 shows the preparation and deployment of SPIDER and the recovery of the ascent unit (edited real-time clips, without sound).}\label{fig:deployment}
\end{figure}

The KM3NeT detection units are lowered to the seabed wound on a launcher vehicle, and buoyancy then unrolls each string as the launcher rises~\cite{km3net}. For TRIDENT, a different solution, the Subsea Precision Instrument Deployer with Elastic Releasing (SPIDER; Fig.~\ref{fig:deployment}), was developed at Shanghai Jiao Tong University~\cite{xue}. The string is pre-assembled on land, wound on a drum, lowered with an anchor base and positioned and oriented on the seabed with the support vessel and a remotely operated vehicle (ROV); a buoyant ascent unit then rises from the base and unwinds the string. Compared with free-fall mooring deployment, which loses positioning accuracy with depth~\cite{km3net,xue}, this approach protects the optical modules and places the anchor where planned; compared with the spherical KM3NeT launcher, which holds at most 18 modules~\cite{km3net}, the drum carries the 20 hybrid digital optical modules (hDOMs) of a TRIDENT string, and its capacity can be increased through the drum diameter, the module spacing or the number of tracks~\cite{xue}. A full-scale lake trial confirmed the predicted rise speed and the payout of all modules~\cite{xue}. For all self-unwinding methods, the horizontal motion of the deployer during unwinding sets the inclination of the string and, in a dense array, the clearance from its neighbours. The design assumed that the ascent unit would rise almost vertically in weak currents, with any small drift following the current. In its first acoustically tracked sea trial, in the South China Sea, the ascent unit instead drifted against the estimated current and then reversed its drift, while yawing about the vertical as it rose. We refer to this combined motion as spiral drift. Whereas the earlier study established the deployment concept and demonstrated the payout in a lake~\cite{xue}, the present work examines this unexpected lateral motion in a deep-sea deployment, its mechanism and its consequences for string positioning.

Several bodies of work bear on this behaviour, but none describes it directly. A cylinder rotating in a uniform stream generates lift normal to the flow and to its axis~\cite{tokumaru,mittal,seifert}; for finite-length cylinders, the aspect ratio $L/d$ (length to diameter) and the three-dimensional flow around the ends modify this force~\cite{wang,yang,badalamenti}. Bodies that rise or fall freely through a fluid follow oscillating or spiralling paths whose character depends on the solid-to-fluid density ratio $\rho_\mathrm s/\rho$ and the moment of inertia~\cite{ern,mathai,toupoint,bouchet}. A self-unwinding deployer differs from both cases. Its rotation rate is imposed by the cable it pays out, the same cable pulls it back towards the anchor, and a sea trial yields positioning and attitude records but usually no simultaneous current profile. Two questions therefore arise: how a unit rising in a weak current could move 10~m against it, a displacement far larger than the positioning scatter and sustained for more than a minute, and why its drift then reversed.

Here we combine the sea-trial records with still-water tests and a dynamic model to show that the drift is consistent with a lateral force fixed to the rotating drum, and that the cable tension, acting at exit points offset from the centre of mass, can yaw the unit and rotate this force with it. Because the cable payout locks the spin ratio, the rotation behind this force is inherent to self-unwinding, and in the model a yaw number and the cable exit geometry determine whether the resulting drift runs straight or curls and limits itself. In the model, the same yaw keeps the excursion of the ascent unit during a 650~m ascent at about a third of that for a fixed axis, and a nondimensional map translates this self-limitation into candidate passive design options.

\section{Results}\label{sec:results}

\subsection{Sea-trial deployment and records}\label{sec:trial}

SPIDER consists of a seabed anchor base (hereafter, the base) and an ascent unit, which comprises an ascent frame and a drum mounted on it (Fig.~\ref{fig:deployment})~\cite{xue}. Before lift-off, the detector string, with its instrument spheres, is wound on the drum, and the lower end of its two load-carrying strength members is fixed to the base; we call these two members, paid out between the drum and the base, the cable. After unlocking, the base stays on the seabed and the ascent unit rises under its net buoyancy; because the cable is held by the base, the drum is forced to rotate and pays out the cable and the spheres one after another.

\begin{figure}[!htb]
\centering
\includegraphics[width=\textwidth]{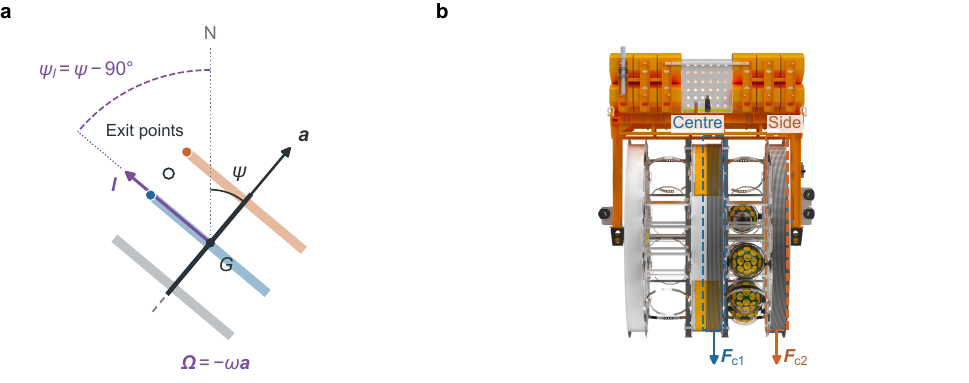}
\caption{\textbf{Directions used in the text and cable exit geometry.} \textbf{a}, Top view of the drum (grey, blue and orange bars: the three tracks, with the cable on the blue centre and orange side tracks), with its axis direction $\vect a$ at azimuth $\psi$, measured clockwise from north, and the lateral unit vector $\vect l=\hat{\vect z}\times\vect a$ at azimuth $\psi_l=\psi-90^\circ$; the drum angular velocity is $\vect\Omega=-\omega\vect a$, the cable exit points of the centre and side tracks (filled circles) and their equivalent exit point (open circle) lie on the $+\vect l$ side, and $G$ is the centre of mass. \textbf{b}, Rear view of the ascent unit, with the drum axis $\vect a$ pointing to the right as in Fig.~\ref{fig:coupling}; dashed boxes mark the centre and side tracks, and arrows show the vertical components of the two cable forces $\vect F_{\mathrm c1}$ and $\vect F_{\mathrm c2}$.}\label{fig:loop}
\end{figure}

The drum axis is nearly horizontal. The drum is about 2.3~m in diameter and 2.0~m wide, and the two cable branches leave it from the centre track and one side track at a radius $R\approx1.13$~m (Fig.~\ref{fig:loop}b; Methods). The string deployed in the trial was 220~m long and carried six working instrument spheres: five hDOMs of the TRIDENT design~\cite{trident} (spheres 1--5) and one further instrumented sphere (sphere~6). Unlike the ballast spheres of earlier trials, all six recorded optical signals. Four buoyancy modules were mounted at the top of the string (Fig.~\ref{fig:deployment}c).

The sea trial took place at a water depth of about 1,900~m (Fig.~\ref{fig:deployment}d--f). We used four records (Methods): the three-dimensional position of an ultra-short baseline (USBL) acoustic transponder on the ascent frame~\cite{paull}, whose track is the trajectory of the ascent unit; depth and heading from an attitude logger fixed to the ascent frame; acceleration and magnetic field from an inertial measurement unit (IMU) inside sphere~6, the last sphere to leave the drum, whose magnetometer we call the sphere-6 magnetometer; and the navigation and video of the ROV, whose track is given by a second USBL transponder mounted on it. Time $t$ is measured from the first USBL fix after lift-off (Methods), height $z$ from the lift-off point on the base, and all directions are azimuths clockwise from north. Drift denotes the horizontal motion of the ascent unit over the ground and slip its horizontal motion relative to the water. The horizontal direction of the positive drum axis is the axis direction, with azimuth $\psi$ (the axis azimuth), and yaw is rotation about the vertical (Fig.~\ref{fig:loop}a).

\subsection{The ascent unit drifted along a curved path with two turns}\label{sec:path}

\begin{figure}[!htb]
\centering
\includegraphics[width=\textwidth]{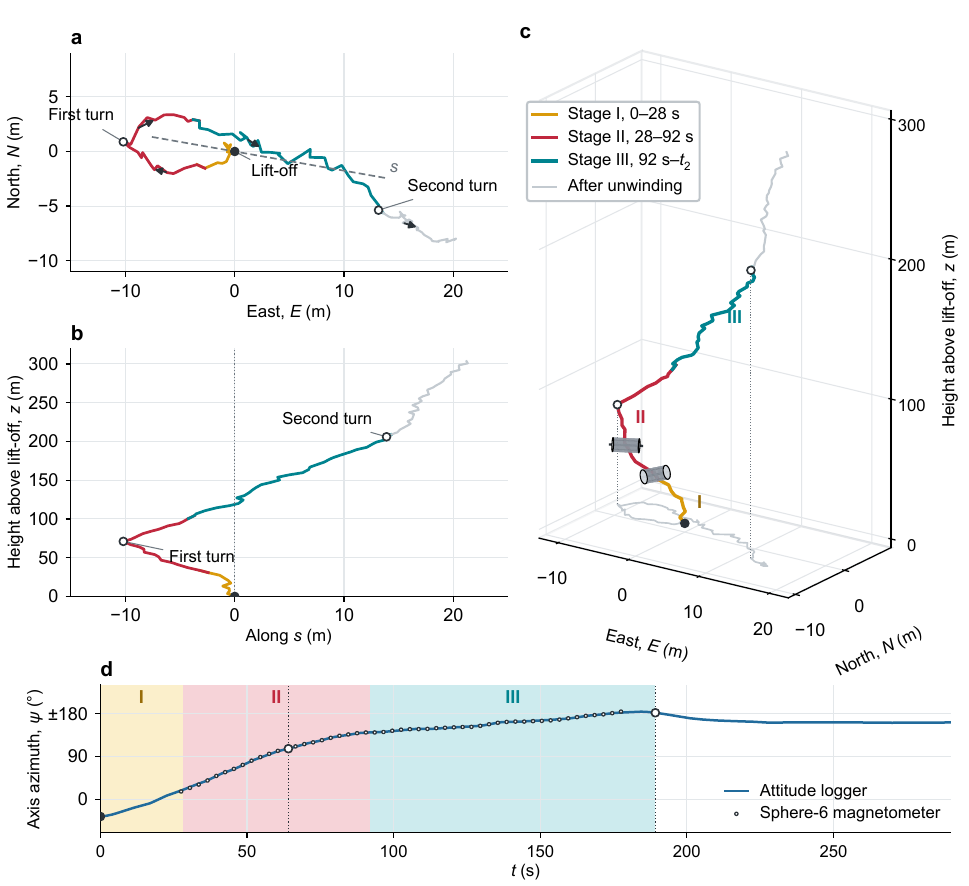}
\caption{\textbf{Trajectory and axis azimuth of the ascent unit over 0--290~s.} All panels are coloured by the three stages defined in the text (I, II, III; grey after $t_2$) and mark lift-off (filled circle) and the first and second turns, $t_1$ and $t_2$ (open circles). \textbf{a}, Horizontal projection; black arrows show the drift direction, and the grey dashed line is the principal direction $s$, midway between the mean drift direction over $t_1$--$t_2$ and the reverse of that over 0--$t_1$. \textbf{b}, Projection onto the vertical plane along $s$. \textbf{c}, Three-dimensional path with the drum drawn as a small cylinder along its axis at two times in stage II (not to scale), and the horizontal path repeated on the seabed; the horizontal scale is exaggerated about six times. \textbf{d}, Axis azimuth $\psi$ from the attitude logger (line) and the sphere-6 magnetometer (circles, every third window), drawn continuously across $\pm180^\circ$; dotted lines mark $t_1$ and $t_2$. Positions and heights are from the USBL record (Methods); no magnetic declination correction is applied.}\label{fig:trajectory}
\end{figure}

Over the first 300~m of ascent, the trajectory contains two turns, the first at $t_1$ and the second at $t_2$ (Fig.~\ref{fig:trajectory}a,b). After lift-off the ascent unit drifted west-southwest. The path then curved clockwise and reached its westernmost point, 10~m west of lift-off, at $t_1\approx64$~s and $z\approx70$~m, while the rise speed stayed at about 1.09~m\,s$^{-1}$. The unit then drifted east-southeast until $t_2\approx189$~s, a displacement of 24~m between the turns; its eastward part, 23~m, is more than 50 times the root-mean-square (r.m.s.) residual of straight-line fits to the eastward position (Methods). The mean drift directions before and after $t_1$ were nearly opposite (Fig.~\ref{fig:trajectory}b), and in three dimensions the path forms a single open loop before straightening above the second turn (Fig.~\ref{fig:trajectory}c). The drift was therefore a large, systematic motion rather than a random disturbance. We divide the unwinding into three stages used throughout the paper: I, the outward drift after lift-off ($0\le t<28$~s); II, the curving of the path, which contains $t_1$ ($28\le t<92$~s); and III, the eastward drift up to $t_2$.

We take the second turn as the end of unwinding: sphere~6 had left the drum about 8~s earlier, and the buoyancy modules then being paid out met a higher resistance, so that the drum slowed sharply. Across $t_2$ the horizontal speed fell from 0.24 to 0.08~m\,s$^{-1}$. This drop in horizontal speed at the end of unwinding already suggests that the rotation drove the drift.

\subsection{The drum axis yaws as the unit rises}\label{sec:yawobs}

The axis direction was obtained from two attitude records (Methods). The primary record is the heading of the gyroscopic sensor in the attitude logger, which differs from the axis azimuth by a constant; this constant was obtained from the sphere-6 magnetometer, which rotated with the drum until sphere~6 left it and, within each revolution, gives the angle between the horizontal geomagnetic component and the drum axis. The two records, and the magnetometers in spheres 2--5, agree to within a few degrees (Supplementary Note~1, Supplementary Table~1 and Supplementary Fig.~1).

At lift-off the axis azimuth was $-36^\circ$. The axis yawed clockwise immediately after lift-off, passing through south and turning by about $220^\circ$ in total by the end of unwinding (Fig.~\ref{fig:trajectory}c,d and Supplementary Fig.~2a). The yaw rate was about 2\degps{} in stages I and II and 0.4\degps{} in stage III (Supplementary Fig.~2b), so the yaw was fastest before and around the first turn and slowed once the path had turned east.

\subsection{The initial drift ran against a weak estimated current}\label{sec:current}

We estimated the current from the track after the second turn and checked its speed independently. With the unwinding ended, we take the lateral force to have vanished, so that the slip decayed within seconds and the ascent unit moved with the current; fits of this relaxation and mean velocities in later windows gave 0.06--0.08~m\,s$^{-1}$ towards the east-southeast (Supplementary Note~2 and Supplementary Table~2). For the check, the ROV inspected the deployed string from the bottom to the buoyancy modules, rising about 220~m while its navigation track moved by only about 1.4~m horizontally. For a uniform current of 0.07~m\,s$^{-1}$, a static cable calculation and an OrcaFlex~\cite{orcaflex} model give a top-end deflection of the string of about 1--2~m, whereas 0.16~m\,s$^{-1}$ would give 6--9~m (Supplementary Fig.~3; Methods), so the ROV observation is consistent with the estimated speed.

A current of this strength does not account for the drift. During the first 60~s the ascent unit moved westwards at about 0.16~m\,s$^{-1}$, against the east-southeast current, which implies a slip speed of 0.2--0.4~m\,s$^{-1}$; between the turns the current would carry the unit about 9~m, less than half of the 24~m observed; and the drift reversal coincided with the yaw of the ascent unit, with which a current varying slowly with depth would not be synchronized. The ascent unit was therefore pushed by a persistent horizontal force whose direction changed during the ascent.

\subsection{The slip follows the drum axis}\label{sec:lift}

The unwinding rotation is the most direct candidate source of this force. Because the cable leaves the drum essentially without slipping, the peripheral speed of the drum nearly equals the payout speed, which is close to the rise speed $V=|v_z|$, the vertical speed relative to the water; the spin ratio $\alpha=\omega R/V$, with $\omega$ the drum angular speed, therefore stays close to one largely independently of the size or speed of the deployer. At this ratio a rotating cylinder generates lift normal to both the flow and its axis~\cite{tokumaru,mittal}. With the drum angular velocity written as $\vect\Omega=-\omega\vect a$, where $\vect a$ is the unit vector along the positive drum axis, the Magnus-type force on a unit rising through the water points along $\vect\Omega\times\hat{\vect z}=\omega\vect l$, where $\vect l=\hat{\vect z}\times\vect a$ is the lateral unit vector, at azimuth $\psi_l=\psi-90^\circ$, which we call the lateral direction (Fig.~\ref{fig:loop}a). This force is fixed to the rotating body and rotates with the axis. The rotation and the direction of the force follow from self-unwinding itself, through the locked spin ratio and the winding sense, whereas the net force, and in particular its magnitude, depends on the configuration, such as how open the drum is and how much of it the frame shields.

\begin{figure}[!t]
\centering
\includegraphics[width=\textwidth]{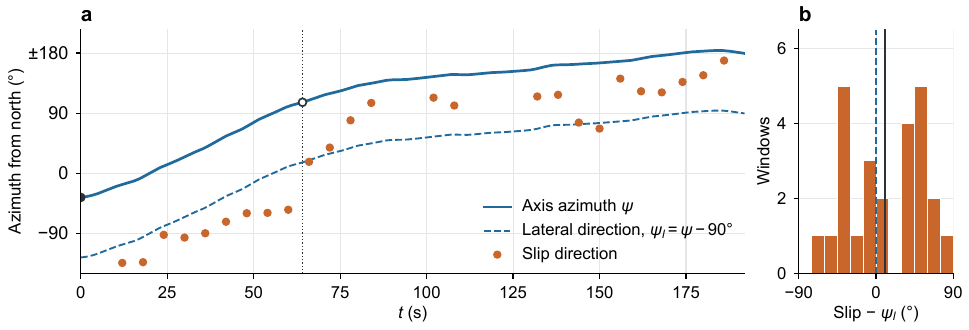}
\caption{\textbf{Axis azimuth, lateral direction and slip direction during unwinding.} \textbf{a}, Axis azimuth $\psi$ from the attitude logger, lateral direction $\psi_l$ and slip direction over 0--$t_2$. The slip direction is obtained from the USBL trajectory after subtracting the current and is shown only for windows with a slip speed of at least 0.1~m\,s$^{-1}$. Lift-off (filled circle) and the first turn $t_1$ (open circle and dotted line) are marked as in Fig.~\ref{fig:trajectory}. Curves are drawn continuously across $\pm180^\circ$. \textbf{b}, Distribution of the deviation of the slip direction from $\psi_l$, positive clockwise, for the windows in \textbf{a}; the dashed line marks $\psi_l$ and the solid line the mean signed deviation, $11^\circ$.}\label{fig:slip}
\end{figure}

If such a force drives the drift, the slip direction, obtained by subtracting the current from the USBL velocities, should rotate with the axis and stay on the $+\vect l$ side of it, within $90^\circ$ of $\psi_l$, whereas a force independent of attitude would show no such relation (Fig.~\ref{fig:slip}). During unwinding the slip direction rotated clockwise by about $300^\circ$, yet in all 25 windows with a slip speed of at least 0.1~m\,s$^{-1}$ it stayed within $90^\circ$ of $\psi_l$ (at most $75^\circ$ from it). Its deviation from $\psi_l$, positive clockwise, averaged $-38^\circ$ before the first turn and $+38^\circ$ after it (overall mean $11^\circ$, mean magnitude $39^\circ$; Fig.~\ref{fig:slip}b and Methods). It also stayed within $90^\circ$ of $\psi_l$ without the current correction, so this result does not depend on the current estimate. The slip thus rotated with the ascent unit and stayed on one side of its axis, the side predicted from the measured sense of rotation without any fitted parameter, as expected for a lateral force fixed to the rotating body. Back-calculated from the horizontal momentum balance, including the cable force (Methods), the lateral force was about 0.7--1.0~kN before the first turn and 0.3--0.6~kN later on, corresponding to lift coefficients of about 0.1--0.4 on the projected drum area.

\subsection{Unwinding alone produces drift in still water}\label{sec:tank}

To separate the effect of the unwinding rotation from that of the current, we examined cylinders unwinding in still water. Each cylinder, of diameter $d$ and length $L$, was wound with a line fixed to the tank floor (Supplementary Fig.~4a) and, like SPIDER, rose under net buoyancy, unwound with a spin ratio close to one and was restrained by its line. The 60 cylinders covered $L/d=1.0$--1.5 (0.86 for the SPIDER drum) and $\rho_\mathrm s/\rho=0.14$--0.91 (0.80 for the loaded ascent unit), all with the same winding sense and the same holder (Methods).

\begin{figure}[!t]
\centering
\includegraphics[width=\textwidth]{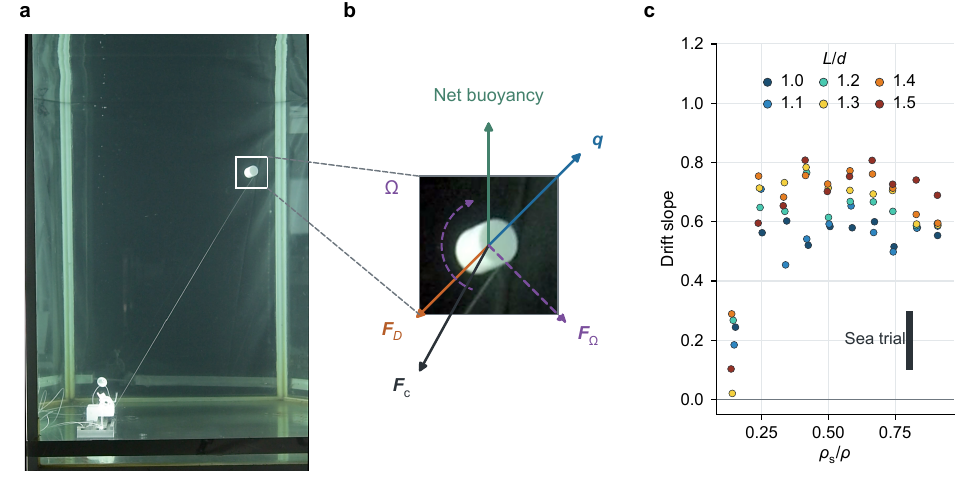}
\caption{\textbf{Still-water unwinding tests.} \textbf{a}, Side-view photograph late in the ascent for $L/d=1$ and $\rho_\mathrm s/\rho=0.83$ (diameter $d$ and length $L$ both 30~mm); the line runs obliquely from the cylinder to its anchor on the tank floor. The video frame is shown after lens correction and mild contrast enhancement for display. \textbf{b}, Enlargement of the boxed region in \textbf{a} with a force sketch: the vertical arrow is the net buoyancy, $\vect q$ the velocity relative to the water, and $\vect F_\mathrm c$ and $\vect F_D$ the line tension and drag; the rotation $\Omega$ and lateral force $\vect F_\Omega$ (dashed) are inferred directions. \textbf{c}, Drift slope of all 60 tests against the density ratio, coloured by $L/d$; the black bar is the ratio of slip speed to rise speed of the ascent unit at sea, 0.1--0.3, at its density ratio of 0.80 ($L/d=0.86$). The set-up is sketched in Supplementary Fig.~4a and the trajectories are shown in Supplementary Fig.~4b.}\label{fig:tank}
\end{figure}

By a height of 15 diameters, all 60 cylinders had drifted to the same side (Fig.~\ref{fig:tank}c; Supplementary Note~3, Supplementary Fig.~4b and Supplementary Table~3). We measure this with the drift slope, the ratio of horizontal to vertical displacement where a trajectory first reaches a height of $15d$; for a fixed axis it plays the role of $\Pi_1$ defined below, and at sea it corresponds to the ratio of slip speed to rise speed. For $\rho_\mathrm s/\rho\ge0.24$ the drift slope was 0.45--0.81 and increased with the aspect ratio, from a mean of 0.57 at $L/d=1.0$ to 0.72 at $L/d=1.5$, whereas the six lightest cylinders ($\rho_\mathrm s/\rho\approx0.14$) drifted less (0.02--0.29) and wandered from side to side higher up. A wake-induced path instability of a freely rising body would not be expected to choose the same side in every run, so we attribute the drift to the unwinding rotation; because all tests shared one winding sense and one holder, a bias of the set-up is not excluded by these tests alone. In the case closest to SPIDER ($L/d=1$, $\rho_\mathrm s/\rho=0.83$), the line ran obliquely from the rising cylinder to its anchor and held the cylinder against the lateral force (Fig.~\ref{fig:tank}a,b). The tests are qualitative rather than scaled: the tank and the sea trial share the locked spin ratio $\alpha\approx1$ and have similar $L/d$ and $\rho_\mathrm s/\rho$, but the Reynolds number based on rise speed and diameter was about $5\times10^3$, against about $1.4\times10^6$ at sea, and the single line of the tank leaves only a small axial exit offset; cylinders whose line was wound unevenly yawed noticeably, and the tests reported here, all with even winding, showed no noticeable yaw (Methods). The tank drift slopes are larger than the ratio of slip to rise speed of 0.1--0.3 at sea (Fig.~\ref{fig:tank}c), consistent with a smaller lift of the partly enclosed SPIDER drum.

\subsection{Offset cable tension yaws the ascent unit}\label{sec:yaw}

Because the lateral force rotates with the axis, any yaw of the ascent unit redirects it, and the cable tension can provide the yaw torque. A tethered body whose cable leaves it at a point offset from its centre of mass obeys a simple heading rule: the cable pulls the exit point towards the anchor, so a heading with the exit point facing the anchor is stable and one with the exit point facing away from it is unstable. In SPIDER the cable leaves the drum tangentially and essentially without slipping, so the exit points lie on the $+\vect l$ side of the axis, the same side as the lateral force (Fig.~\ref{fig:loop}). With equal tension in the two cable branches, the equivalent exit point relative to the centre of mass $G$ is $\vect p_e=x_e\vect a+R\vect l$, with an axial offset $x_e\approx0.40$~m (Methods), so the resultant cable force does not pass through the centre of mass. For a total tension $F_\mathrm c$ and horizontal position $\vect p_h$ relative to lift-off, the horizontal cable force and the yaw torque are
\begin{equation}
 \vect F_{\mathrm c,h}=-F_\mathrm{c}\,\frac{\vect p_h+\vect p_e}{\sqrt{|\vect p_h+\vect p_e|^2+z^2}},\qquad
 \Gamma_z=-\hat{\vect z}\cdot\left(\vect p_e\times\vect F_{\mathrm c,h}\right),
 \label{eq:yaw}
\end{equation}
and the yaw obeys $I_z\ddot\psi+K_\psi\dot\psi=\Gamma_z$, with $I_z$ the yaw inertia including added inertia and $K_\psi$ a yaw damping coefficient; $\psi$ and $\Gamma_z$ are both positive clockwise viewed from above. A gyroscopic yaw torque from pitching of the spinning drum is negligible: with the centre of buoyancy above the centre of mass, a hydrostatic restoring moment keeps the axis within a few degrees of the horizontal, and the resulting torque is below 1~N\,m, about 1\% of the cable torque during the first turn (Methods).

\begin{figure}[!t]
\centering
\includegraphics[width=\textwidth]{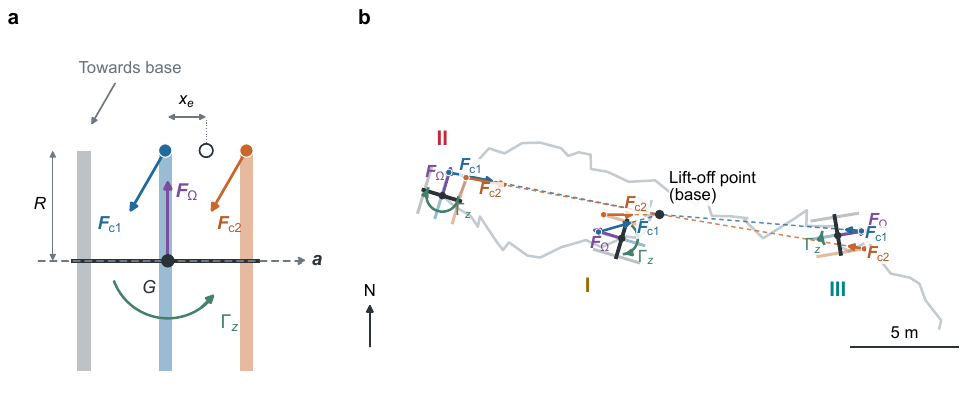}
\caption{\textbf{Offset cable tension at the two exit tracks and the resulting yaw.} \textbf{a}, Top view of the forces on the drum, drawn as in Fig.~\ref{fig:loop}a with the axis $\vect a$ pointing to the right: the exit points (blue and orange dots) and the equivalent exit point (open circle) lie on the same side as the lateral force $\vect F_\Omega$, and the horizontal cable components $\vect F_{\mathrm c1}$ and $\vect F_{\mathrm c2}$ towards the base produce an anticlockwise yaw torque ($\Gamma_z<0$) for the base direction shown. \textbf{b}, The ascent unit, drawn to scale on the measured trajectory with the measured axis direction, at one time in each stage of Fig.~\ref{fig:trajectory} (numerals in the stage colours): in stage I the exit points face away from the base, in stage II the ascent unit yaws, and in stage III the lateral force points east. Horizontal cable forces are computed from equation~\eqref{eq:yaw} with the measured position and height and point towards the base below the lift-off point (dashed extensions); arrow lengths and $\Gamma_z$ arcs are scaled to their relative magnitudes, and $\vect F_\Omega$ indicates direction only.}\label{fig:coupling}
\end{figure}

The cable torque of equation~\eqref{eq:yaw} thus turns the exit points towards the base. In stage I, the lateral force pushes the ascent unit away from the base while the exit points also face away from it. As the cable inclines, its torque yaws the unit until the exit points and the lateral force face the base; the force has then reversed and the path bends back at $t_1$ (Fig.~\ref{fig:coupling}). Once the unit has passed over the base, more than 100~m of cable has been paid out, the cable is nearly vertical and the torque is smaller, consistent with the lower yaw rate in stage III. The spiral drift thus arises from a feedback loop: the lateral force drives the drift, the cable torque drives the yaw, and the yaw redirects the lateral force.

\subsection{A coupled yaw--translation model reproduces the first turn}\label{sec:sim}

\begin{figure}[!htb]
\centering
\includegraphics[width=\textwidth]{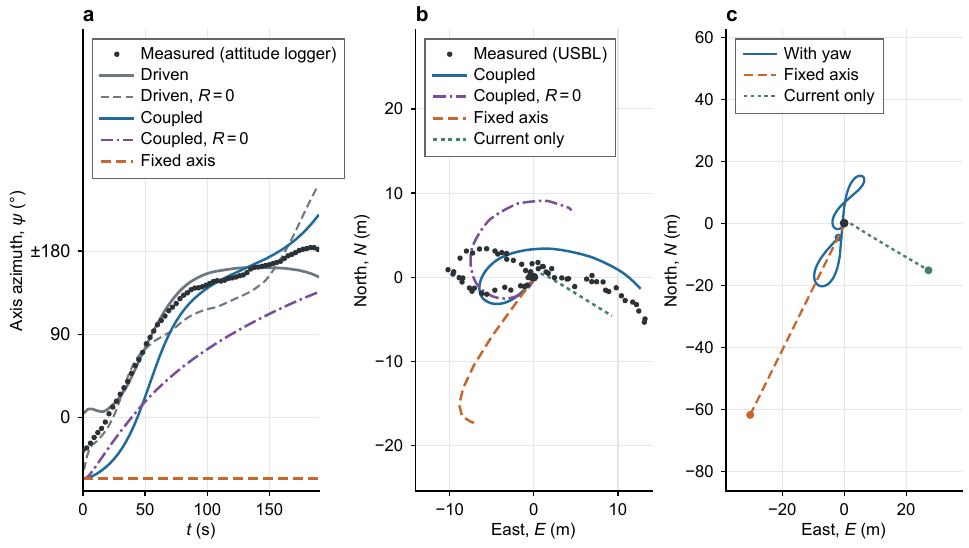}
\caption{\textbf{Computed yaw and drift compared with observations.} \textbf{a}, Axis azimuth over 0--$t_2$ recorded by the attitude logger (Measured (attitude logger), every 3~s; it differs from the sphere-6 magnetometer azimuths used in the fits by less than $1^\circ$ r.m.s.) and computed by the trajectory-driven yaw model (Driven) and the coupled model (Coupled); $R=0$ removes only the radial cable-exit offset: the trajectory-driven case is refitted, whereas the coupled case keeps the other reference parameters, and Fixed axis holds the azimuth at its initial value. \textbf{b}, Horizontal trajectories over 0--$t_2$ measured by USBL (Measured (USBL)) and computed by the coupled cases in \textbf{a} and by a current-only case; each case has the same colour and line style in \textbf{a}--\textbf{c}. \textbf{c}, 650~m ascent under a constant lateral force of 0.46~kN with yaw (With yaw) and with a fixed axis, and with the current alone; dots mark the end points. Azimuth curves are drawn continuously across $\pm180^\circ$.}\label{fig:sim}
\end{figure}

We tested the cable-torque mechanism in two steps (Methods); both are calibrated on the same sea trial and are therefore consistency checks of the mechanism rather than independent validation. First, the smoothed measured trajectory drives the yaw equation alone. Fitting the tension-to-damping ratio and the initial azimuth $\psi_0$ to the sphere-6 magnetometer azimuths reproduced the yaw with an r.m.s. error of about $9^\circ$ (Fig.~\ref{fig:sim}a); removing the radial exit offset ($R=0$) and refitting raised the error to about $21^\circ$. The fitted initial azimuth, however, lies about $40^\circ$ from the $-36^\circ$ recorded at lift-off. Started from the recorded value, the axis lies close to the unstable direction, so the sense of the computed yaw is set by sub-metre horizontal displacements in the first 10--15~s, which neither the USBL nor the known geometry of the base resolves (Supplementary Note~4).

In the second step, a coupled model solves the horizontal translation and the yaw together:
\begin{equation}
 \begin{aligned}
 M_h\dot{\vect v}_h&=F_\Omega\,\vect l_\beta(\psi)+\vect F_{\mathrm c,h}-K_h(\vect v_h-\vect U_h),\\
 I_z\ddot\psi+K_\psi\dot\psi&=\Gamma_z,
 \end{aligned}
 \label{eq:sim}
\end{equation}
where $M_h$ and $K_h$ are the horizontal effective mass and linearized damping, $\vect U_h$ is the current, $\vect l_\beta$ is $\vect l$ rotated anticlockwise by an empirical phase $\beta$ that allows for asymmetric flow around the partly enclosed drum, and the lateral force $F_\Omega$ is taken to be proportional to the number of spheres still on the drum, an empirical law that follows the fall of the back-calculated force during unwinding. The cable tension and $K_h$ were fixed by the vertical force balance, which gives $F_\mathrm c=1.10$~kN for the reference vertical drag coefficient $C_D=0.9$ (Methods). Four parameters (the lateral load per sphere, $\beta$, $K_\psi$ and $\psi_0$) were fitted jointly to the USBL positions up to $t_2$ and to the sphere-6 magnetometer azimuths, with the current fixed at its estimate. The reference solution, with a mean lateral force of 0.46~kN, turned eastwards at $t_\mathrm{rev}=55$~s (observed $t_1=64$~s) and moved 19~m between the observed turns (observed 24~m), with r.m.s. errors of about 3~m in position and $30^\circ$ in azimuth (Fig.~\ref{fig:sim}a,b). Its fitted initial azimuth lies about $30^\circ$ from the recorded value; fixing it at the recorded value improves the azimuth fit but halves the displacement between the turns, while the westward drift and its reversal are retained (Supplementary Note~4 and Supplementary Table~4). Supplementary Table~5 lists for each input and parameter whether it was measured, taken from the design, assumed, inferred or fitted.

To isolate each link of the mechanism, we changed one condition at a time while keeping all other fitted values. Without the lateral force, the unit never moved west. With the axis held at its initial azimuth, the unit turned east only at 128~s, once the lateral force had declined, and moved 8~m between the observed turns, against 19~m with yaw. With the radial exit offset removed ($R=0$), the axial offset still yawed the unit and turned its drift east, but the azimuth and position errors doubled. In the model, the lateral force thus produces the westward drift, and its rotation with the cable-driven yaw brings the reversal close to the observed time and more than doubles the displacement between the turns.

The westward drift and its reversal persist when the yaw inertia, the offset and law of the lateral force, the yaw damping, $\beta$ and the drag coefficient are varied: every case drifts west before turning east, with $t_\mathrm{rev}=51$--70~s, and so does every one of 24 refits in which the drag coefficient, the current and the force law are varied together ($t_\mathrm{rev}=50$--65~s; Supplementary Note~5 and Supplementary Table~4). The record supports a lateral force that decreases during unwinding but does not determine the form of this decrease, and over the bracketed drag coefficient the refitted solutions trade azimuth error against displacement between the turns. Calibrated on the first 100~s alone, the model misses the later path by 9.3~m r.m.s.: it reproduces the westward drift and its reversal but does not predict the later path in detail.

\subsection{Yaw reduces the modelled drift of longer strings}\label{sec:regime}

For longer strings, we ran the model for a specified 650~m ascent at the observed rise speed with a constant lateral force equal to the calibrated mean, 0.46~kN, and all other values as calibrated (Fig.~\ref{fig:sim}c). With yaw, the path curled into a spiral, and its maximum horizontal excursion from lift-off, 22~m, was about a third of the 69~m reached with the axis held fixed. Across the model tests in Supplementary Table~4, and for a calibration on the first 100~s alone, the excursion with yaw remained 0.23--0.58 of that with a fixed axis (Supplementary Note~5). In the joint refits the ratio was 0.26--0.59 for solutions like the reference and 0.05--0.85 for a second group with a weaker westward drift; the yaw reduced the excursion in every case.

\begin{figure}[!htb]
\centering
\includegraphics[width=\textwidth]{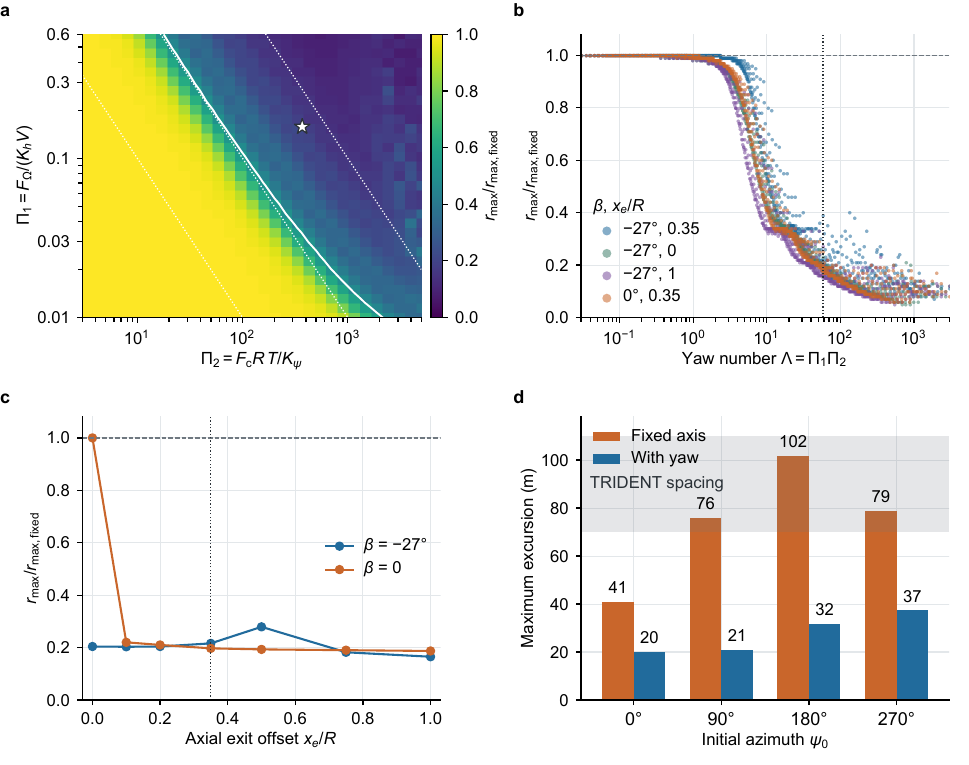}
\caption{\textbf{Nondimensional map of the yaw self-limitation in the 650~m scenario.} \textbf{a}, Ratio of the maximum horizontal excursion with yaw to that with a fixed axis, $r_\mathrm{max}/r_\mathrm{max,fixed}$, without current for $\beta=-27^\circ$ and $x_e/R=0.35$, as a function of the drift slope of a fixed axis $\Pi_1$ and the yaw authority of the cable $\Pi_2$; the solid white line marks a ratio of 0.5, the dotted lines yaw numbers $\Lambda=\Pi_1\Pi_2=1$, 10 and 100, and the star the calibrated SPIDER unit. \textbf{b}, The same ratio against $\Lambda$ for all grid points of four combinations of $\beta$ and $x_e/R$; the dotted line marks the SPIDER unit. \textbf{c}, Ratio at the grid point nearest the SPIDER unit versus the axial exit offset $x_e/R$; for $\beta=0$ and $x_e=0$ the cable exerts no yaw torque and the axis keeps its heading. The dotted line marks the SPIDER geometry. \textbf{d}, Maximum excursion at the same point with the estimated current of 0.07~m\,s$^{-1}$ towards $120^\circ$, for four initial azimuths $\psi_0$; at $\psi_0=0^\circ$ the initial lateral force points at $-63^\circ$, against the current. The grey band is the 70--110~m string spacing planned for TRIDENT. All results are model calculations (Methods and Supplementary Note~6).}\label{fig:regime}
\end{figure}

Within the model, a nondimensional scan shows that this reduction is a property of a drum yawed by its own cable rather than of the calibrated values (Fig.~\ref{fig:regime}; Methods and Supplementary Note~6), and its control parameter follows from the mechanism. With a fixed axis, the lateral force makes the unit slip sideways at a speed of order $F_\Omega/K_h$, so that the drift, and with it the cable, is inclined to the vertical by about $\Pi_1=F_\Omega/(K_hV)$, the drift slope of a fixed axis. At this inclination the cable exerts a yaw torque of order $F_\mathrm cR\,\Pi_1$, which yaws the overdamped unit at a rate $F_\mathrm cR\,\Pi_1/K_\psi$. Over the ascent time $T$ the cable can therefore yaw the unit by at most
\begin{equation}
 \Lambda=\Pi_1\Pi_2=\frac{F_\Omega F_\mathrm cR\,T}{K_hV K_\psi},\qquad \Pi_2=\frac{F_\mathrm cR\,T}{K_\psi},
 \label{eq:lambda}
\end{equation}
in radians, where $\Pi_2$ is the yaw authority of the cable over the ascent; we call $\Lambda$ the yaw number. For $\Lambda\lesssim1$ the lateral force keeps its direction and the drift is straight; for $\Lambda\gg1$ the force is redirected repeatedly during the ascent, so the path curls and the excursion limits itself. The scan confirms both limits. The accumulated yaw grows in proportion to $\Lambda$ for $\Lambda<1$, and the ratio of the excursion with yaw to that with a fixed axis follows a common trend in $\Lambda$ for all 13 exit-point geometries scanned in which the cable exerts a yaw torque (Fig.~\ref{fig:regime}a,b; Supplementary Note~6): it stays above 0.92 for $\Lambda<1$, falls below one half at $\Lambda\approx7$--24, depending on the geometry, and is 0.04--0.44 (medians 0.08--0.20) beyond $\Lambda=100$. The SPIDER unit, with $\Pi_1=0.16$ and $\Pi_2=369$, has $\Lambda\approx60$, inside the self-limiting regime: its yaw damping could be about five times larger before the ratio rose to one half.

The self-limitation requires the equivalent exit point to lie off the line of action of the lateral force. For a symmetric unit with $x_e=0$ and $\beta=0$, the cable exerts no yaw torque and the ratio is one, as for a locked heading; an axial offset of $x_e/R=0.1$, the smallest tested, already restores a ratio of 0.22 (Fig.~\ref{fig:regime}c). In the estimated current, the fixed-axis excursion ranges from 41 to 102~m over four initial azimuths and reaches the 70--110~m string spacing planned for TRIDENT~\cite{trident} in three, whereas the yawing unit stays within 20--37~m at the same azimuths, least when the initial lateral force points against the current (Fig.~\ref{fig:regime}d). On a finer scan of the initial azimuth, in steps of $0.25^\circ$, the yawing unit stays within 37~m for 94\% of the azimuths and peaks at 51~m where the sense of its yaw changes, whereas the fixed-axis excursion is at least 70~m for 58\% of them (Supplementary Note~6).

In stronger currents the same cable torque yaws the unit until the lateral force points roughly upstream (Supplementary Note~7). Below $U^*=F_\Omega/K_h\approx0.17$~m\,s$^{-1}$ (so that $U^*/V=\Pi_1$), the lateral force can balance the drag of the current and keep the unit near the anchor: in a uniform current of 0.15~m\,s$^{-1}$ the yawing unit stays within 9~m of lift-off, against about 65~m for the current alone; above $U^*$ the current dominates, but the excursion is still less than half of that for the current alone. In the weak estimated current and in a weak shear, by contrast, the unit keeps looping and the lateral force does not settle upstream. These are scenario estimates: the model neglects the drag of the paid-out string, which deflects the top of a 700~m KM3NeT string by about 100~m in a current of 0.15~m\,s$^{-1}$~\cite{km3net}, and treats the cable as straight. For a 650~m string of the trial type in a uniform current normal to it, the drag on the strength members and the electro-optical cable (Supplementary Note~2) is 0.04--0.05~kN at 0.07~m\,s$^{-1}$, about a tenth of the lateral force, but 0.17--0.24~kN at 0.15~m\,s$^{-1}$ and more in stronger currents (Supplementary Note~7); the spheres add less than a tenth of this. Above about 0.15~m\,s$^{-1}$ the excursions computed here are therefore indicative only.

\section{Discussion}\label{sec:discussion}

\begin{figure}[!htb]
\centering
\includegraphics[width=0.62\textwidth]{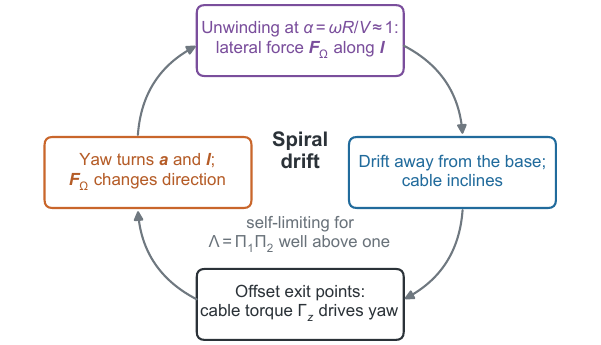}
\caption{\textbf{Mechanism of the spiral drift.} The unwinding rotation, with its spin ratio $\alpha=\omega R/V$ locked near one by the cable payout, produces a lateral force $\vect F_\Omega$ along $\vect l$; the drift it causes inclines the cable; the cable tension at the offset exit points yaws the unit; and the yaw rotates $\vect a$, $\vect l$ and the lateral force. For a yaw number $\Lambda=\Pi_1\Pi_2$ (equation~\eqref{eq:lambda}) well above one, the loop curls the path and limits the excursion.}\label{fig:summary}
\end{figure}

The sea trial shows that a self-unwinding deployer does not simply rise along its cable, and three general results follow from it (Fig.~\ref{fig:summary}). First, because the payout locks the spin ratio near one, the rotation, inherent to self-unwinding, produces a lateral force that is fixed to the body; it appeared both at sea, where the slip stayed on the side of the axis predicted without any fitted parameter, and in still water at a Reynolds number about 300 times lower. Second, a cable that leaves the body at a point offset from its centre of mass makes the heading with the exit point facing the anchor stable, so the cable yaws the body and redirects the force with it. Third, in the model, the competition between the drift that the force produces and the yaw that this drift induces is measured by a yaw number, $\Lambda$: whenever the cable exerts a yaw torque, the drift runs straight for $\Lambda\lesssim1$ and curls and limits itself for $\Lambda\gg1$. Unlike freely rising bodies, whose path instabilities are set by wake shedding, density ratio and moment of inertia~\cite{ern,mathai}, SPIDER has its rotation imposed kinematically by the cable payout and its attitude controlled by the torque of the cable, whose yaw stability rule has no direct counterpart in untethered motion.

For deployment design, the yaw that bends the path back also limits it, and the nondimensional map suggests three passive design options, to be evaluated for each array and current regime. First, the heading can be left free to yaw: a fin, a heading lock or an exit geometry symmetric about the line of the lateral force would remove the cable yaw torque and return the unit to the fixed-axis regime. Second, the cable needs enough yaw authority, a yaw number of a few tens for the expected lift, and an equivalent exit point kept off the line of action of the lateral force; a larger exit radius, a higher payout tension and a compact frame with little yaw damping raise the yaw authority, and because $\Pi_2$ grows with the ascent time, longer strings lie deeper in this regime. Third, the initial azimuth, which SPIDER already sets with the ROV, can be chosen from a current measurement so that the initial lateral force points against the current; in the model the excursion is then about 20~m, against up to 51~m at the least favourable azimuths scanned. These measures reduce the excursion of the ascent unit without thrusters or heading control; their effect on the clearance of the whole string from its neighbours depends on the string shape and the current profile and needs to be confirmed with distributed string dynamics and measured currents. Drift estimates for self-unwinding deployment should therefore include both the lift of the rotating drum and the yaw produced by the cable geometry.

The spherical KM3NeT launcher offers a contrast. It also rises under buoyancy and unrolls its string, rotating once per 6.3~m of payout, so its spin ratio is likewise close to one. Its sea trials recorded the translational and rotational speeds and a slow precession of the launcher, which was brought back towards the upright, parallel position of the two ropes by a torque from the mounting of the optical modules and, in one array, by spacer bars between the ropes; no horizontal track of the ascent has been published, however~\cite{km3net}. Its two ropes leave side by side from one of three circular tracks on a 2.18~m sphere~\cite{km3net}, whereas the SPIDER cable leaves from two tracks 0.85~m apart, which keeps its equivalent exit point offset along the axis. In the present model an exit point close to the line of action of the lateral force gives little cable yaw torque, and any lateral force would then produce straight rather than spiral drift; acoustic tracking of a spherical launcher during unrolling would test this inference.

The same yaw twists the string, whose paid-out part is held at the base, by about 0.6 revolutions during unwinding. The two tensioned strength members, held apart by spreaders, resist twisting like a bifilar suspension, and spheres 2--5 returned to within a few degrees of their unyawed azimuths in the minutes after leaving the drum (Supplementary Note~8).

The explanation rests on one sea trial, in which the near-seabed current and the tension in the two cable branches were not measured, and the model was calibrated on that trial with a bracketed drag coefficient, so it is a calibrated mechanistic description rather than an independently validated prediction. The yaw of about 2\degps{} immediately after lift-off exceeds that computed from the early path; the cable torque therefore explains the yaw of the first turn but does not exclude a further contribution near the seabed. Further sea trials in which the initial azimuth and the exit offset are varied, synchronized measurements of current, attitude and branch tension, and tank tests with reversed winding, a locked drum and offset exit points would test the model as a predictor for other string lengths, together with the design options above.

In summary, the unanticipated spiral drift of a self-unwinding deployer in the deep sea can be explained by the coupling between rotation-induced lift and cable-induced yaw, and in the model the same yaw keeps the excursion of the ascent unit during a 650~m ascent at about a third of that for a fixed axis. Because these ingredients are present whenever a rotating drum pays out a tethered string, the yaw self-limitation can be deliberately designed into self-unwinding deployers for dense deep-sea detector arrays, given a sufficient yaw number and an offset cable exit.

\section{Methods}\label{sec:methods}

\subsection{Sea-trial records, coordinates and terminology}
The water depth at the trial site was 1,853~m. The working parts of the three drum tracks have an outer diameter $D=2.304$~m and an axial width of 1.97~m; the centrelines of the centre and side tracks, from which the two cable branches leave, are 0.85~m apart axially, and the exit radius of 1.12--1.15~m is represented by $R=1.132$~m. The six spheres had design heights of 50, 79.6, 109.2, 138.8, 168.4 and 198~m, and the magnetometers in spheres 2--5 served as checks of the sphere-6 magnetometer. The ROV frames in Fig.~\ref{fig:deployment}e,f were cropped and enhanced for display only; no structure was added.

Horizontal positions are given as east and north coordinates, with the horizontal position vector $\vect p_h$ measured from the lift-off point; $z$ is the height above lift-off and $\hat{\vect z}$ the upward unit vector. Azimuths are measured clockwise from north between $-180^\circ$ and $180^\circ$. USBL positions are referenced to true north, whereas the axis azimuth is derived from the geomagnetic field and is therefore referenced to magnetic north; the magnetic declination in the trial area is a few degrees~\cite{igrf}, small compared with the direction changes discussed here, so no correction was applied. Besides drift and slip, we use displacement for the change of horizontal position between two times, deflection for the static displacement of the deployed string in a current, and offset only for the geometric offsets of the cable exit points and of the line of action of the lateral force.

\subsection{Attitude logger and time alignment}
The attitude logger on the ascent frame recorded depth from a pressure gauge and heading from a gyroscopic sensor without magnetometer aiding, both at 10~Hz on one clock, from about 100~s before lift-off to $t=290$~s. The heading is relative, with its zero set at power-on, and the sensor is rigidly fixed to the frame, so the axis azimuth equals the logged heading plus a constant. Matching the logged heading, averaged over each magnetometer window, to the sphere-6 magnetometer azimuths gave this constant and a time shift, with an r.m.s. difference below $1^\circ$; matching the logged depth to the USBL depth gave a time shift that agreed with it to within one USBL fix interval. The attitude logger, the IMU and the USBL were not synchronized in hardware; they were aligned through the magnetic azimuth and the depth, and the IMU record of sphere~6 needed no correction beyond its own time stamps. The attitude logger places lift-off 1.9~s before the first USBL fix of the ascent, which defines $t=0$. The IMUs in spheres 2--5 share a separate clock that was referred to the attitude logger through their magnetometer azimuths (Supplementary Note~1). Heights from the depth gauge are about 1\% smaller than those from USBL, a difference in scale that we attribute to instrument error. Heights and rise speeds quoted in the text are from the depth gauge, whereas Fig.~\ref{fig:trajectory}, Supplementary Table~2 and the model use the USBL record.

\subsection{Drift velocities and positioning uncertainty}
Near the second turn, piecewise straight-line fits to the eastward position leave an r.m.s.\ residual of about 0.43~m, against an eastward displacement of 23.4~m between the turns, so speeds and turns were derived only from relative displacements over tens of seconds rather than from absolute positions. The mean horizontal velocity in a window is the displacement between its two boundaries, with the east and north positions interpolated linearly between fixes, divided by its duration; speeds and directions before and after a turn are means over 25--5~s before and 5--25~s after it. Slip directions were evaluated from straight-line fits to the positions in 30 windows of 15~s centred every 6~s between $t=12$ and 186~s, after subtracting the mean velocity of the current-estimate window (Supplementary Table~2). The 25 windows with a slip speed of at least 0.1~m\,s$^{-1}$, 9 before the first turn and 16 after it, were used; in the other five the slip speed, 0.03--0.08~m\,s$^{-1}$, is comparable to or below that of the current, and the slip direction, which in one of them lies $117^\circ$ from $\psi_l$, is sensitive to the current estimate. The first and second turns are at $t_1=64.1$~s ($z=70.0$~m) and $t_2=189.25$~s ($z=203.8$~m); the three stages of the main text end at $t=28$~s, 92~s and $t_2$.

\subsection{Axis azimuth from the magnetometer}
The accelerometer in sphere~6 measures the gravity direction, from which the drum axis $\vect a$ and the vertical $\hat{\vect z}(t)$ are found in sensor coordinates. Within one revolution, the magnetic field measured by the rotating sphere can be written as
\begin{equation}
 \vect B(t)=\vect B_0+B_\perp\,\vect a\times\hat{\vect z}(t)+B_z\,\hat{\vect z}(t),
 \label{eq:mag}
\end{equation}
where all vectors are in sensor coordinates, $\vect B_0$ is constant and includes the sensor bias, the geomagnetic component along the axis and the field of the steel structure rotating with the unit, and $B_\perp$ and $B_z$ are the geomagnetic components along the horizontal direction $\vect a\times\hat{\vect z}$ and along the vertical. Least-squares fits over windows of about 7~s, the mean duration of one drum revolution, give $B_a=\vect B_0\cdot\vect a$, $B_\perp$ and $B_z$. For a locally uniform geomagnetic field and a nearly horizontal axis, yaw only changes the projection of the horizontal geomagnetic vector on the body-fixed axes, so that $(B_a-\bar B_a)^2+(B_\perp-\bar B_\perp)^2=B_H^2$, where $B_H$ is the magnitude of the horizontal geomagnetic field. The points $(B_a,B_\perp)$ therefore lie on a circle independent of the spatial path of the unit, and constant magnetic biases, as well as a constant tilt of the axis, only move its centre~\cite{vasconcelos}. With the fitted centre $(\bar B_a,\bar B_\perp)$ as origin, the axis azimuth is
\begin{equation}
 \psi=\operatorname{atan2}\left[-(B_\perp-\bar B_\perp),\,B_a-\bar B_a\right].
 \label{eq:psi}
\end{equation}
Because equation~\eqref{eq:psi} uses only the direction of the horizontal geomagnetic component relative to the axis, the magnetometer needs no absolute calibration. The fitted vertical component stayed constant within 4\%, the horizontal components stayed within 0.8\% of a circle, and doubling the fitting window changed $\psi$ by no more than $2.3^\circ$. The sign of $\vect a$ was chosen so that $\vect\Omega=-\omega\vect a$ with $\omega>0$. The same procedure, with a separate circle for each sphere, was applied to spheres 2--5.

\subsection{Current estimation}
With the vertical relative velocity dominant, linearizing the horizontal drag gives, for the slip velocity $\vect q=\vect v-\vect U$ of the ascent unit~\cite{fossen},
\begin{equation}
 M_h\dot{\vect q}_h+K_h\vect q_h=\vect F_h,\qquad
 M_h=m+C_Am_\mathrm{d},\quad K_h=\tfrac12\rho\,C_DA_zV,
 \label{eq:relative}
\end{equation}
where $\vect F_h$ is the horizontal force other than drag, $m=1{,}676$~kg the design mass of the ascent unit, $m_\mathrm d=2{,}085$~kg its displaced mass, $C_A=1$ the added-mass coefficient, $\rho=1{,}025$~kg\,m$^{-3}$ the seawater density, and $C_D$ and $A_z$ the vertical drag coefficient and its reference area. Linearizing for a small horizontal slip assumes that the drag stays aligned with the relative velocity, that is, an effectively isotropic drag of the nearly cubic unit at small incidence, so that the same $C_DA_z$ sets the horizontal damping; the bracket of $C_D$ examined below spans $K_h=1.78$--3.56~kN\,s\,m$^{-1}$. During steady unwinding, the net buoyancy $F_B=(m_\mathrm d-m)g=4.01$~kN is balanced by the vertical drag $\tfrac12\rho C_DA_zV^2$ and by the cable tension, which we take as vertical because the cable inclination stays small. We referred the drag to $A_z=D^2=5.31$~m$^2$, following the locked-drum calibration of an earlier SPIDER configuration, which gave $C_D=0.645$ in a 1:4 scale wind-tunnel test and 0.610 by computational fluid dynamics (X. Guo, Y. Chen, X. Guo and X. Tian, \emph{J. Unmanned Undersea Syst.}, in the press). We treat these values as a lower bound for the trial, because the drum rotation, the cable payout and the additional frame structure add drag. An upper bound follows from the balance itself: a non-negative tension at the measured rise speed of 1.09~m\,s$^{-1}$ requires $C_D\le1.24$. For comparison, a simplified model in which the ascent unit is replaced by a rectangular box of its plan dimensions ($2.3\times2.0$~m$^2$), with the drag coefficient of a square prism of length-to-width ratio near 1, about 1.15~\cite{dnvh103}, gives $C_D\approx1.0$ on $A_z$. We therefore examined $C_D=0.6$--1.2 (Supplementary Table~4) and used the mid-range value $C_D=0.9$ as the reference. The vertical drag is then 2.91~kN, so that $F_\mathrm c=1.10$~kN of the net buoyancy is carried by the cable, and $M_h=3{,}761$~kg, $K_h=2.67$~kN\,s\,m$^{-1}$ and $\tau=M_h/K_h=1.4$~s (1.1--2.1~s over the range of $C_D$). After the second turn, $\vect F_h$ was taken as zero; $V=0.95$~m\,s$^{-1}$ then gives $K_h=2.33$~kN\,s\,m$^{-1}$ and $\tau=1.6$~s (1.2--2.4~s), and the horizontal velocity relaxes as $\vect v_h(t)=\vect U_h+\vect q_2\,e^{-(t-t_2)/\tau}$, where $\vect U_h$ is the current velocity and $\vect q_2$ the slip velocity at $t_2$. The piecewise fits of this law are described in Supplementary Note~2; with USBL fixes about 3~s apart they do not resolve $\tau$, so the window means, which start 50~s after $t_2$, when any relaxation has died out, are the main basis of the current estimate.

\subsection{Lateral force from the momentum balance}
The lateral force was back-calculated from the horizontal momentum balance of equation~\eqref{eq:sim},
\begin{equation}
 \vect F_\Omega=M_h\dot{\vect v}_h+K_h(\vect v_h-\vect U_h)-\vect F_{\mathrm c,h},
 \label{eq:backcalc}
\end{equation}
every 0.5~s between 10 and 182~s, with $\vect v_h$ and $\dot{\vect v}_h$ from local quadratic fits to the USBL positions over $\pm7$~s, $\vect F_{\mathrm c,h}$ from equation~\eqref{eq:yaw} with the attitude-logger azimuth, and $M_h$, $K_h$ and $F_\mathrm c$ from the vertical balance. No parameter is fitted. For $C_D=0.9$ and a current of 0.07~m\,s$^{-1}$ towards $120^\circ$, the median force is 0.82~kN (10th--90th percentiles 0.53--1.12~kN) before the first turn and 0.46~kN (0.20--0.73~kN) between the first turn and the time sphere~6 left the drum; the drag on the slip contributes 0.68 and 0.40~kN, the cable 0.15 and 0.05~kN and the inertia about 0.12~kN. Over $C_D=0.6$--1.2 and currents of 0.06--0.08~m\,s$^{-1}$ towards $105^\circ$--$130^\circ$, the medians span 0.70--0.98~kN and 0.31--0.60~kN, which on the projected drum area ($D\times1.97$~m) at the rise speed of 1.09~m\,s$^{-1}$ correspond to lift coefficients of 0.25--0.36 and 0.11--0.22.

\subsection{Static deflection of the deployed string}
ROV video and navigation were aligned by on-screen time and depth. In the static calculation the 220~m string (two strength members and an electro-optical cable; Supplementary Note~8) was a flexible line anchored at the base and free at the top; in a uniform current, its tension and inclination were integrated from the top down, with the six spheres and the four buoyancy modules as point loads. The inputs for the strength members, the electro-optical cable, the spheres and the buoyancy modules, including drag coefficients from computational fluid dynamics, are listed in Supplementary Note~2. An OrcaFlex 11.4~\cite{orcaflex} three-dimensional model of the same configuration, set up independently of the static calculation, was run for 0.07~m\,s$^{-1}$ and current directions between $0^\circ$ and $180^\circ$.

\subsection{Still-water unwinding test}
Printed cylinders of diameter $d=30$~mm and length $L=30$--45~mm ($L/d=1.0$--1.5 in steps of 0.1) were made with ten infill levels, giving $\rho_\mathrm s/\rho=0.14$--0.91 from their measured masses and nominal volumes, 60 combinations in all. Each was wound with a thin line anchored to a slider on the holder (Supplementary Fig.~4a), held by a spring clamp and released from rest in still water. Because the line leaves the cylinder at a slightly varying axial position, an unevenly wound line produced a noticeable yaw, and only runs with even winding and no noticeable yaw were retained; nine configurations were filmed again for this reason, and each configuration is represented by one run. Positions were tracked in lens-corrected side-view video and normalized by $d$; the nine repeated runs were tracked separately in the same image scale, a procedure that reproduces the drift slopes of twelve first runs to within 0.034 (Supplementary Note~3); the drift slope is $y/z$ where a trajectory first reaches $z=15d$. For the case in Fig.~\ref{fig:tank}a,b, velocities were averaged over 3.5--4.0~s, after the initial acceleration.

\subsection{Yaw calculations and model calibration}
Both calculations assume a nearly horizontal drum axis, equal tension in the two cable branches carried by quasi-static straight segments, and a height $z(t)$ interpolated linearly from the USBL record; they use $R=1.132$~m, $x_e=0.396$~m (the axial offset is about 0.33~m with all spheres loaded and 0.40~m after they have left the drum) and $z_\mathrm{eff}=\max(z,1~\mathrm{m})$ close to the seabed. The lateral force acts through the centre of mass in the reference case; an axial offset $\delta_a$ of its line of action would add a torque of about $F_\Omega\delta_a$, about 6~N\,m for 1~cm and 0.6~kN, against an r.m.s. cable torque of about 100~N\,m during the first turn, and offsets of $\pm1$~cm were tested. Because the buoyancy material of the ascent frame sits above the drum, the centre of buoyancy of the loaded ascent unit lies about 0.25~m above its centre of mass (an estimate for the initial loaded configuration), so that the buoyancy of 20.5~kN gives a hydrostatic restoring stiffness in pitch and roll of about 5~kN\,m\,rad$^{-1}$. This moment keeps pitch oscillations small, so the gyroscopic yaw torque that they would generate through the angular momentum of the drum is not a primary yaw source. The pitch moment of the offset cable tension, $F_\mathrm cx_e\approx0.4$~kN\,m, would tilt the axis statically by about $4^\circ$--$5^\circ$, of the same order as the $1^\circ$--$4^\circ$ tilt from the horizontal shown by the sphere-6 accelerometer, which increased as the spheres left the drum. For a rotating mass of at most 800~kg at the track radius, the angular momentum of the drum is below 940~N\,m\,s; the yaw torque from the measured change in tilt is then below 1~N\,m, about 1\% of the cable torque. Conversely, yaw at 2--4\degps{} produces a gyroscopic pitch torque of at most 70~N\,m, about one-sixth of $F_\mathrm cx_e$; it tilts the axis by less than $1^\circ$ and is a secondary contribution to the measured tilt.

In the trajectory-driven calculation, the horizontal trajectory, smoothed by local quadratic fits over $\pm7$~s, was inserted into equation~\eqref{eq:yaw}, and the yaw equation was integrated with a prescribed response time $I_z/K_\psi=1.36$~s and zero initial yaw rate. $F_\mathrm c/K_\psi$ and $\psi_0$ were fitted by bounded least squares~\cite{scipy} to 151 overlapping sphere-6 magnetometer windows between 28 and 178~s, with unwrapped angles; the fit gave $F_\mathrm c/K_\psi=0.29$~m$^{-1}$\,s$^{-1}$, $\psi_0=4.5^\circ$ and an r.m.s. error of $9.1^\circ$ for the reference case, and $F_\mathrm c/K_\psi=2.23$~m$^{-1}$\,s$^{-1}$, $\psi_0=-57.0^\circ$ and $20.6^\circ$ for $R=0$. With only a few metres of cable paid out, a horizontal displacement of 0.5--1~m already gives a torque comparable to the 100~N\,m of the first turn, which is why the computed yaw from the recorded initial azimuth depends on the first metres of the path (Supplementary Note~4).

In the coupled model, equation~\eqref{eq:sim}, $F_\Omega=f_\mathrm b\,\kappa(t)$, where $\kappa(t)$ is the number of spheres remaining on the drum, decreasing from 6 to 0 at the design heights, on the assumption that the decrease comes from the protruding spheres while the drum spin rate, set by the payout, stays nearly constant (Supplementary Note~5); the measured times at which spheres 2--6 left the drum correspond to heights 1.3--2.5~m below these design heights (Supplementary Note~1). $M_h=3{,}761$~kg, $K_h=2.67$~kN\,s\,m$^{-1}$ and $F_\mathrm c=1.10$~kN were fixed (see Current estimation), the current was uniform at 0.07~m\,s$^{-1}$ towards $120^\circ$, and the effective yaw inertia was $I_z=I_{z,\mathrm{RB}}+I_{z,\mathrm A}=3{,}000$~kg\,m$^2$~\cite{fossen}, of which the rigid-body part from the three-dimensional model is 1,180~kg\,m$^2$; the total is a modelling assumption that includes the unknown added inertia. The simulation started at rest at $t=0$, neglecting the 1.9~s between lift-off and the first USBL fix, and ran to $t_2$. The four unknowns $f_\mathrm b$, $\beta$, $K_\psi$ and $\psi_0$ minimized
\begin{equation}
 S=\sum_i\left|\vect p_h^{\mathrm{mod}}(t_i)-\vect p_h^{\mathrm{obs}}(t_i)\right|^2
   +w_\psi^2\sum_j\left[\psi^{\mathrm{mod}}(t_j)-\psi^{\mathrm{mag}}(t_j)\right]^2,
 \label{eq:fit}
\end{equation}
with positions in metres, unwrapped angles in radians, $\psi^{\mathrm{mag}}$ the sphere-6 magnetometer azimuth and a scaling weight $w_\psi=5$~m\,rad$^{-1}$, over the 63 USBL fixes and the same magnetometer windows. The fit gave $I_z/K_\psi=1.5$~s, $f_\mathrm b=128$~N, $\beta=-27.0^\circ$ (the force $27^\circ$ clockwise of $\vect l$, on the same side as the mean signed deviation of the slip, $11^\circ$), $K_\psi=2{,}018$~N\,m\,s and $\psi_0=-66.7^\circ$. Formal standard errors from the Jacobian of the fit, which neglect the correlation of the residuals in time and therefore understate the uncertainty, are 7~N for $f_\mathrm b$, $0.9^\circ$ for $\beta$, $2.1^\circ$ for $\psi_0$ and 8\% for $K_\psi$, and $f_\mathrm b$, $\beta$ and $K_\psi$ are strongly correlated (correlation coefficients 0.66--0.90). The resulting ratio $F_\mathrm c/K_\psi=0.55$~m$^{-1}$\,s$^{-1}$ is larger than in the trajectory-driven calculation, because the computed westward excursion, and with it the cable inclination, is smaller than observed. The errors and the times $t_\mathrm{rev}$ at which the computed drift turns east are listed for the reference solution and all tests in Supplementary Table~4. For the drag-coefficient tests, $F_\mathrm c$ and $K_h$ were recomputed from the vertical balance, and each fit was started from the reference values and from a second initial guess, keeping the solution with the lower cost; the test with $\psi_0$ fixed at the recorded value was refitted in the same way. The control runs in Fig.~\ref{fig:sim} and the fixed-parameter tests in Supplementary Table~4 start from the reference values without refitting. The 650~m scenario used a rise speed of 1.09~m\,s$^{-1}$ and a constant lateral force of 0.46~kN, the mean of the reference solution.

The yaw damping is taken as linear. During the ascent every part of the unit moves through the water at the rise speed $V\approx1.09$~m\,s$^{-1}$, whereas yaw adds a tangential velocity of only a few centimetres per second; expanding the quadratic drag of the plan area about this vertical stream gives $K_\psi\approx\tfrac12\rho C_DVJ_z$, with $J_z$ the polar second moment of the plan area, the same linearization that gives $K_h$. For $C_D=0.9$ this gives 1.8--2.4~kN\,m\,s, which brackets the fitted 2.02~kN\,m\,s. The quadratic damping usual for vehicles in still water~\cite{fossen,cely} remains only for the side faces, adds 4\%--14\% at the recorded yaw rates and delays $t_\mathrm{rev}$ by 1.7--3.3~s, whereas a purely quadratic damping would need a coefficient about 20 times the physical estimate (Supplementary Note~9).

\subsection{Numerical integration}
The equations were integrated with the classical fourth-order Runge--Kutta method, splitting the integration at the times the spheres left the drum and at interpolation nodes. With all parameters fixed, reducing the step and comparing with a high-order adaptive solution~\cite{hairer,scipy} changed positions by less than $10^{-7}$~m and $t_\mathrm{rev}$ by less than 0.001~s (Supplementary Note~10).

\subsection{Nondimensional scan of the 650~m scenario}
Equation~\eqref{eq:sim} was solved for the 650~m scenario with a constant lateral force over $\Pi_1=0.01$--0.6 and $\Pi_2=3$--5,000 (31 logarithmically spaced values each), varying $F_\Omega$ and $K_\psi$ with all other values at the reference. The axial offset ratio $x_e/R$ was varied from 0 to 1 with $\beta=-27^\circ$ and $\beta=0$ without current, and three ratios were run with the estimated current from four initial azimuths; for $x_e/R=0.35$ at the grid point nearest the reference unit, the initial azimuth was also scanned in steps of $0.25^\circ$. Each run was compared with the same case with the axis held fixed. The yaw number of equation~\eqref{eq:lambda} is an upper estimate: in the scan the accumulated yaw for $\Lambda<1$ is proportional to $\Lambda$ and at most 0.81 of it, depending on $\beta$ and $x_e/R$ (Supplementary Note~6). Figure~\ref{fig:regime}c,d uses the grid point nearest the reference unit ($\Pi_1=0.153$, $\Pi_2=329$); step sizes and convergence are given in Supplementary Note~6.

\subsection{Statistical analyses}
The sea-trial analysis rests on one deployment. Neighbouring USBL fixes and overlapping magnetometer windows are correlated in time, so they are not independent samples, and the fits are deterministic least-squares fits of this single record. Model errors are therefore reported as r.m.s. residuals, and the back-calculated lateral force as the median and the 10th--90th percentiles over the evaluation times. The formal standard errors of the coupled fit understate the uncertainty for the same reason and are given only together with the parameter correlations (Yaw calculations and model calibration); the robustness of the conclusions is assessed instead by bracketing the inputs, refitting and changing one or several conditions at a time (Supplementary Note~5 and Supplementary Table~4). The deviation of the slip direction from the lateral direction is summarized by its signed mean and its mean magnitude over the windows with a slip speed of at least 0.1~m\,s$^{-1}$. The still-water tests are summarized by the mean and range of the drift slope over the six lengths at each infill level (Supplementary Table~3) and by its mean over the nine infill levels with $\rho_\mathrm s/\rho\ge0.24$ at each length; with one run per configuration, these include run-to-run scatter. No hypothesis tests were performed.

\backmatter

\bmhead{Data availability}
The USBL, attitude-logger, IMU, ROV navigation and tank-test data that support the findings of this study are available from the corresponding author upon reasonable request.

\bmhead{Code availability}
The analysis and simulation code used in this study is available from the corresponding author upon reasonable request. Calculations used Python with NumPy and SciPy~\cite{scipy}, and the three-dimensional string model was run in OrcaFlex 11.4~\cite{orcaflex}.

\bmhead{Acknowledgements}
This work was supported by the National Key Research and Development Program of China (Grant No. 2023YFC3107404), the National Natural Science Foundation of China (Grant No. 52422110) and the Science and Technology Commission of Shanghai Municipality (Grant No. 22JC1410100). We are grateful for this support and thank the TRIDENT collaboration for its guidance and assistance.

\bmhead{Author contributions}
Xu Guo: conceptualization, methodology, software, validation, investigation, formal analysis, data curation, visualization, writing (original draft) and writing (review and editing). Yu Chen: investigation, validation and writing (review and editing). Si Zou: investigation, data curation and writing (review and editing). Chang Huang: methodology, software and formal analysis (drag coefficients of the string components and OrcaFlex calculations) and writing (review and editing). Xiaoxian Guo: conceptualization, supervision, project administration and writing (review and editing). Junchao Ma: investigation, resources and writing (review and editing). Hualin Mei: supervision and writing (review and editing). Xinliang Tian: conceptualization, methodology, supervision, funding acquisition and writing (review and editing).

\bmhead{Competing interests}
Shanghai Jiao Tong University has filed a Chinese patent application (application No.~202611985336.7, pending) on a method for controlling the lateral drift of a rolling ascent body and a deployment device, which relates to the design options discussed in this paper. Xu Guo, Yu Chen, Xiaoxian Guo and Xinliang Tian are among the inventors on this application. The other authors declare no competing interests.

\bmhead{Tool use}
Sea-trial positions were measured by USBL, and attitudes by IMUs in the deployer and string modules; ROV video was used for visual checks. Analyses, simulations and figures were produced with custom Python code, tank-video tracking used a YOLO detector, cable statics used OrcaFlex, and the deployer geometry came from SolidWorks. An AI assistant (ChatGPT, OpenAI) was used to help write and debug analysis and plotting code, edit grammar and LaTeX typesetting, and check reference metadata against Crossref. All analyses, results and references were checked by the authors, who take full responsibility for the content.


\end{document}